%% file: main.tex
\documentclass{article}

\usepackage{PRIMEarxiv}

\usepackage[utf8]{inputenc} % allow utf-8 input
\usepackage[T1]{fontenc}    % use 8-bit T1 fonts
\usepackage{amsmath}
\usepackage{amsthm}
\newtheorem{theorem}{Theorem}[section]
\providecommand{\ket}[1]{\lvert #1\rangle}
\providecommand{\PublishersNote}{}
\providecommand{\cright}{}
\usepackage{hyperref}       % hyperlinks
\hypersetup{hidelinks}      % hyperlinks
\usepackage{url}            % simple URL typesetting
\usepackage{booktabs}       % professional-quality tables
\usepackage{array}
\usepackage{tabularx}
\usepackage{amsfonts}       % blackboard math symbols
\usepackage{nicefrac}       % compact symbols for 1/2, etc.
\usepackage{microtype}      % microtypography
\usepackage{lipsum}
\usepackage{fancyhdr}       % header
\usepackage{graphicx}       % graphics
\graphicspath{{media/}}     % organize your images and other figures under media/ folder

\title{Quantum-Assisted Session Authentication in Quantum-Augmented Networks}

\author{%
  Nitin Jha\thanks{Corresponding author: Nitin Jha, \texttt{njha1@students.kennesaw.edu}.} \\
  Kennesaw State University \\
  Department of Computer Science \\
  Marietta, Georgia, USA \\
  \texttt{njha1@students.kennesaw.edu}
  \And
  Prateek Paudel \\
  Kennesaw State University \\
  Department of Computer Science \\
  Marietta, Georgia, USA \\
  \strut
  \And
  Abhishek Parakh \\
  Kennesaw State University \\
  Department of Computer Science \\
  Marietta, Georgia, USA \\
  \strut
}

\begin{document}
\maketitle

\begin{abstract}
    {
\textbf{Introduction:} Quantum communication protocols are commonly studied for key distribution, secure direct communication, quantum signatures, and identity authentication. However, just as classical networks rely on session tokens to authenticate application sessions, quantum-augmented networks will also need lightweight session-layer mechanisms that provide freshness, transcript binding, replay resistance, and confirmation that two parties derived the same session material. This paper introduces the Quantum Secret Session Token (QSST) framework for this intermediate session layer.\vspace{4pt}\\
\textbf{Materials and methods:} QSST uses quantum-derived raw material (bit-strings), followed by information reconciliation, error verification, privacy amplification with a two-universal hash family, and MAC-based confirmation, to establish a transcript-bound session token and directional confirmation keys. The construction is formulated as a wrapper around an underlying quantum entropy-generation primitive.\vspace{4pt}\\
\textbf{Results:} We show that, if the underlying quantum phase and reconciliation procedure produce a reconciled string with sufficient smooth conditional min-entropy after public leakage, then QSST extracts session material that is close to uniform from the adversary's perspective. We show that the probability that both parties accept unequal session material is at most $2^{-\nu}$, where $\nu$ is the verification-hash length. We analyze token secrecy using the quantum leftover hash lemma and transcript binding under MAC unforgeability. For sequential sessions, we bound the probability that a receiver accepts a previously recorded tag, assuming its current verification key is close to uniform and independent of the adversary's view before confirmation.\vspace{4pt}\\
\textbf{Conclusions:} QSST derives a session token and two directional confirmation keys from reconciled quantum data. Its secrecy guarantee requires an independently established bound on the entropy remaining after public disclosures. The Ping-Pong and three-stage exchanges illustrate how two protocols can supply the raw bits.
}
\end{abstract}
% ============================================================
% MAIN MANUSCRIPT
% ============================================================

\input{sections/introduction}

\input{sections/materials-methods}

\input{sections/results}

\input{sections/discussions}

%\input{sections/conclusions}

% ============================================================
% BACK MATTER
% ============================================================

\input{sections/acknowledgments}

\input{sections/funding}

\input{sections/author-contributions}

\input{sections/conflict-of-interest}

\input{sections/data-availability}

% These sections are only required when applicable.
% Do not uncomment them unless the corresponding files exist.

%\input{sections/institutional-review-board}

%\input{sections/informed-consent}

%\input{sections/supplementary-materials}

% ============================================================
% JOURNAL CLOSING SECTIONS
% ============================================================

\input{sections/publishers-note}

\input{sections/copyright}

% ============================================================
% REFERENCES
% ============================================================

\bibliographystyle{unsrt}
\bibliography{main}

\end{document}

%% file: sections/introduction.tex
\section{Introduction}
\label{introduction}

Most of the quantum communication research is focused on establishing security in a communication network through quantum key distribution (QKD)~\cite{jha2025quantum}, quantum conference key agreement (QCKA)~\cite{murta2020quantum, proietti2021experimental, jha2025improved}, quantum secure direct communication (QSDC)~\cite{jha2024joint}, etc.  Modern networked systems also need mechanisms for authentication, transcript binding, replay resistance, and session confirmation, particularly when communication is established dynamically rather than through long-lived pre-shared secrets. These requirements are already important in widely used classical security protocols such as TLS 1.3, which helps two parties agree on a secure communication session~\cite{barker2017recommendation, dowling2021cryptographic, canetti2001}. Related problems have been studied through quantum signature protocols, quantum identity authentication, and session-authentication mechanisms~\cite{shaban2024secured,prajapat2024designing,arrazola2015multiparty,li2020quantum, wang2021experimental}. These approaches primarily focus on key establishment, message transmission, identity verification, or signature-style authentication. Less focus has been given to the intermediate session layer, where two parties need a short-lived artifact that confirms freshness, binds the public session context, and bounds the probability that a receiver accepts a confirmation tag from an earlier session.

This paper studies the intermediate problem in the setting of quantum-augmented networks. We define a quantum-augmented network as a hybrid architecture in which classical communication and control mechanisms are supplemented by quantum links or quantum-capable nodes~\cite{illiano2022quantum, jha2024ml, jha2025towards}. In such a network, quantum resources may not be available or necessary for every communication flow. Instead, they can be invoked selectively for high-value security functions, such as control-plane protection, session confirmation, or generation of fresh secret material for sensitive/private sessions. In classical networks, once two parties have authenticated, applications rely on short-lived session state, such as session identifiers, resumption secrets, or session tokens, to authenticate later requests in the same session without repeating the full handshake~\cite{dowling2021cryptographic, canetti2001}. Quantum-augmented networks need an analogous object. This motivates a protocol that does not simply output a long-term shared key, but instead converts quantum-derived entropy into a short-term session token that applications can use to secure an individual session.

We propose the Quantum Secret Session Token (QSST) framework to address this. QSST uses raw secret material produced by an underlying quantum entropy generation primitive, applies privacy amplification, and derives a short-term session token together with confirmation keys. The resulting token is thus bound to a public transcript containing the party identifiers, session identifier, fresh nonces, protocol parameters, and public quantum-phase information. The confirmation keys are then used to authenticate transcript-bound confirmation messages. Quantum session-specific key material has also been considered in recent quantum key-agreement protocols~\cite{luo2024dynamic}, and QKD keys have been integrated into TLS~1.3~\cite{rubiogarcia2024qkdtls}. These works focus on establishing or transporting a key. QSST instead addresses the step after key material exists: it binds that material to a public session transcript, derives directional confirmation keys, and bounds correctness, secrecy, and replay in an abort-aware manner. The protocol assumes that the public coordination needed for session setup can be integrity-protected, while the quantum layer contributes fresh secret entropy that is converted into a session-specific token. This separation is important: the classical layer binds the communicating parties and public transcript, whereas the quantum layer supplies fresh token material for the particular session. Here, session authentication means that two parties who already share an authenticated classical channel confirm that they hold the same fresh, transcript-bound session token, which their applications can then use to authenticate the session's later traffic. QSST is analyzed as a wrapper around an underlying quantum communication primitive. The protocol-specific derivation of finite-key entropy bounds for the illustrative Ping-Pong and three-stage exchanges is outside the scope of this work.

The main contributions of this work are as follows. (i) We formalize a session-layer wrapper that turns reconciled quantum-derived bits into a transcript-bound token and two directional confirmation keys. (ii) We give abort-aware bounds for correctness and token secrecy, the latter holding after the confirmation tags are public (Theorems~\ref{thm:correctness}-\ref{th:ts}). (iii) We bound replay across sequential sessions in which each confirmation key is derived afresh, allowing Eve quantum memory across sessions (Theorem~\ref{thm:replay-resistance}). Unlike QKD followed by a computational key-derivation function, QSST's token and confirmation keys are information-theoretically close to uniform before confirmation, and the token remains secret after the tags are public.

The work is structured as follows. Sec~\ref{sec:materials-methods} discusses the system model and the three different phases of the proposed protocol. Sec~\ref{sec:results} analyzes four security properties (correctness, token secrecy, transcript binding, and replay resistance) and discusses parameter sizing and a comparison with authenticated QKD. Sec~\ref{sec:discussion} discusses limitations and future extensions, including multi-party session-token establishment.

%% file: sections/materials-methods.tex
\section{Materials and methods}
\label{sec:materials-methods}

QSST takes as input the raw bit strings that Alice and Bob obtain from a quantum communication protocol. In the example below, they concatenate the bits retained from a Ping-Pong exchange adapted from Bostr{\"o}m and Felbinger~\cite{bostrom2002pingpong} and from Kak's three-stage exchange~\cite{kak2006three}. Either exchange can be replaced, or a single protocol can supply the entire raw string. In each case, Alice and Bob reconcile their strings, verify agreement, and apply privacy amplification to derive the session token and two directional confirmation keys. The secrecy result applies when an independent analysis of the chosen quantum protocol establishes the entropy bound specified in Phase~III.

\subsection{System Model}

Alice and Bob use trusted devices for the generation of their private random bit sequences. The quantum states are shared over an unauthenticated quantum channel, which Eve can access. We assume that Eve controls the quantum channel on every traversal, may perform arbitrary coherent attacks, and may retain quantum memory across rounds, phases, and sessions. Alice and Bob coordinate over an authenticated public classical channel.

Alice opens a session by sending $(\mathrm{ID}_A,\mathrm{ID}_B,\mathsf{sid},N_A,\mathsf{params})$ to Bob, where $\mathsf{sid}$ defines a new session identifier. Bob checks the identities and proposed parameters and replies with $(\mathsf{sid},N_A,N_B)$. Each party samples its own nonce uniformly and independently from $\{0,1\}^{\eta}$. The classical channel authenticates the sender and contents of each coordination message. Eve may read, delay, or block these messages. Each party checks that a received message belongs to the expected session and protocol step.

For the two-phase example, $\mathsf{params}$ specifies the round counts $m$ and $r$, the positive test sample sizes $t_{\mathrm{pp}}$ and $t_{\mathrm{Kak}}$, and the thresholds $\tau_{\mathrm{pp}}^{\mathrm{ctrl}}$, $\tau_{\mathrm{pp}}^{\mathrm{msg}}$, and $\tau_{\mathrm{Kak}}$. It also specifies the reconciliation code, the verification and extraction hash families, the confirmation MAC and its tag length ($t_\mathrm{MAC}$), and the security parameters $\varepsilon$ and $\varepsilon_{\mathrm{PA}}$. The verification hash has $\nu$ output bits. The extractor produces $L=\lambda+\kappa_A+\kappa_B$ bits for the token and the two directional confirmation keys.

Bob reports each quantum phase's test decision over the authenticated channel. A party aborts locally if a required test cannot be evaluated, a protocol check fails, or an expected message does not arrive by the session deadline. On abort, it discards any candidate token and keys. For example, the Ping-Pong test requires at least one control round and at least $t_{\mathrm{pp}}$ message rounds.

Let $H:\{0,1\}^*\to\{0,1\}^{\lambda}$ be collision-resistant and let
$\parallel$ denote concatenation of unambiguously encoded fields.
The parties compute

\begin{equation}
    T_0 = H\left(\mathrm{ID}_\mathrm{A}||\mathrm{ID}_\mathrm{B}|| \mathrm{s}_\mathrm{id}||N_A||N_B  \right).
\end{equation}
This transcript seed, $T_0$, is public and session-fresh  because Alice and Bob each contribute a fresh nonce.

\begin{figure*}[!htpb]
    \centering
    \includegraphics[width=0.85\linewidth]{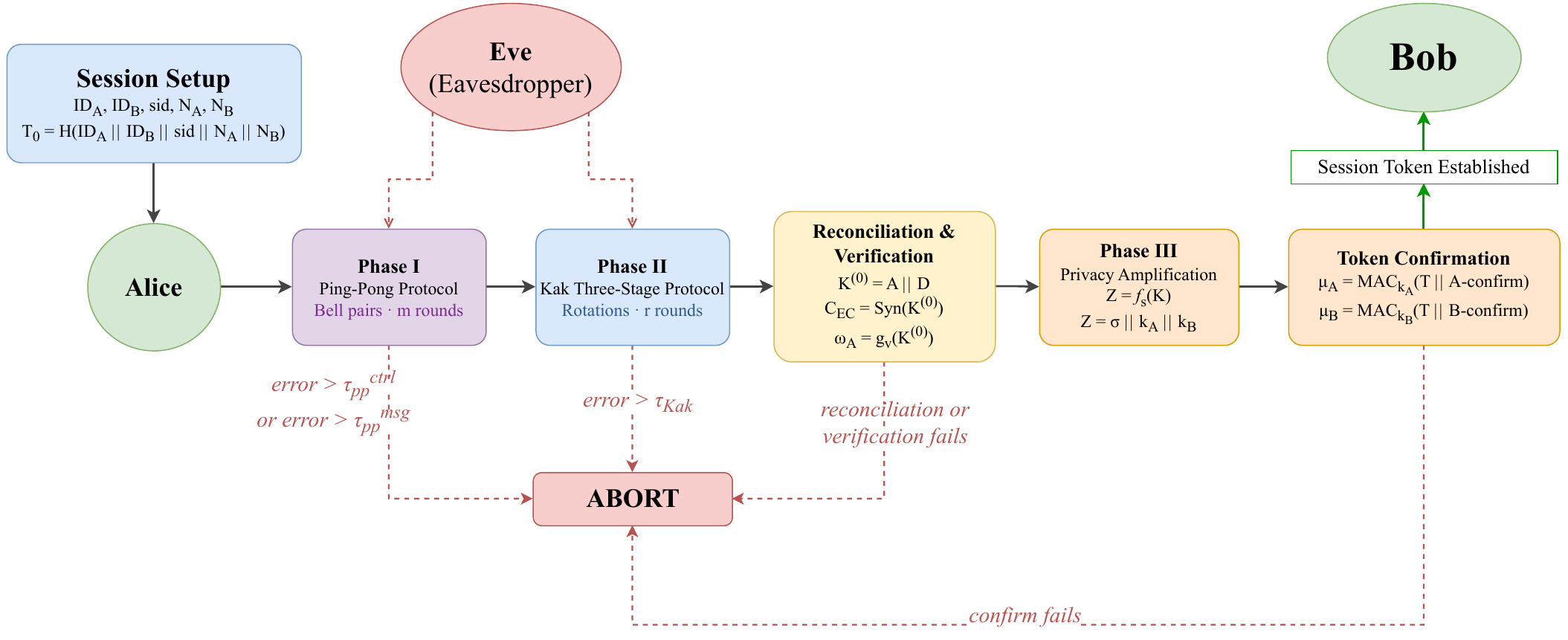}
    \caption{Schematic representation of the QSST Protocol. In this example, a Ping-Pong exchange (Phase I) and Kak's three-stage exchange (Phase II) generate the raw bits for QSST. Other quantum protocols can supply the same input to the session layer. The protocol aborts if the observed error rate in either quantum phase exceeds its threshold, or if confirmation fails.}
    \label{fig:protocol}
\end{figure*}
Figure~\ref{fig:protocol} shows the overall structure of our proposed protocol, including the two phases and the final confirmation loop.

\subsection{Phase I: Ping-Pong secret-string Generation with Control Mode}

For each round, $i \in \{1,\dots,m\}$:

\begin{enumerate}
    \item Bob prepares
    \begin{equation}
        \ket{\Phi^+}_{h_i t_i} = \frac{1}{\sqrt{2}}(\ket{00} + \ket{11}),
    \end{equation}
    keeps the home qubit $h_i$, and sends the travel qubit $t_i$ to Alice.

    \item Alice independently selects a mode,
    \begin{equation}
        m_i \xleftarrow{\$} \{\mathrm{MSG}, \mathrm{CTRL}\}.
    \end{equation}
    Throughout this paper, the notation ($x \xleftarrow{\$} \mathcal{X}$) means that ($x$) is sampled uniformly at random from the finite set ($\mathcal{X}$). We also write ($\mathsf{bits}=\{0,1\}$).

    \item If $m_i=\mathrm{MSG}$, Alice samples a fresh random bit $a_i\xleftarrow{\$}\mathrm{bits}$ and applies
    \begin{equation}
        U_i = Z^{a_i}
    \end{equation}
    to the travel qubit. She then returns the qubit to Bob.

    \item Bob performs a Bell-basis measurement on $(h_i,t_i)$. In the ideal case,
    \begin{equation}
        a_i = 0 \Rightarrow \ket{\Phi^+}, \qquad a_i = 1 \Rightarrow \ket{\Phi^-}.
    \end{equation}
    Bob records $\hat a_i=0$ for $\ket{\Phi^+}$ and $\hat a_i=1$ for $\ket{\Phi^-}$. For any other Bell outcome, he records an erasure $\hat a_i=\perp$. An erasure in the test sample counts as a mismatch. If any retained message round contains an erasure, Bob aborts before reconciliation.

    \item If $m_i=\mathrm{CTRL}$, Alice does not encode a message bit. Instead, she randomly chooses a basis
    \begin{equation}
        b_i \xleftarrow{\$} \{Z,X\},
    \end{equation}
    measures the travel qubit $t_i$ in basis $b_i$, and records the outcome $x_i \in \mathrm{bits}$. She then announces $(m_i,b_i,x_i)$ to Bob over the authenticated classical channel.

    \item Bob measures his home qubit $h_i$ in the same basis $b_i$, obtaining an outcome $y_i \in \mathrm{bits}$. Since the shared state is $\ket{\Phi^+}$, the ideal honest-channel expectation is
    \begin{equation}
        x_i = y_i.
    \end{equation}
    If this condition is violated, the control round is marked as erroneous.
\end{enumerate}

Let,
\begin{equation}
    C_\mathrm{pp} = \{i : m_i = \mathrm{CTRL}\}
\end{equation}
denote the set of Ping-Pong control rounds, and let,
\begin{equation}
    M_\mathrm{pp} = \{i : m_i = \mathrm{MSG}\}
\end{equation}
denote the set of Ping-Pong message rounds. Bob computes the observed control-mode error rate
\begin{equation}
    \hat e_\mathrm{pp}^{\mathrm{ctrl}}
    =
    \frac{1}{|C_\mathrm{pp}|}
    \big|\{i \in C_\mathrm{pp} : x_i \neq y_i\}\big|.
\end{equation}
If
\begin{equation}
    \hat e_\mathrm{pp}^{\mathrm{ctrl}} > \tau_\mathrm{pp}^{\mathrm{ctrl}},
\end{equation}
the protocol aborts.

From the message rounds, Alice selects, uniformly at random, a test subset
\begin{equation}
    S_\mathrm{pp} \subseteq M_\mathrm{pp}
\end{equation}
of size $t_\mathrm{pp}$ and reveals the bits $\{a_i : i \in S_\mathrm{pp}\}$ on the authenticated classical channel. Bob compares them with $\{\hat a_i : i \in S_\mathrm{pp}\}$ and computes the observed Ping-Pong message-mode test error rate
\begin{equation}
    \hat e_\mathrm{pp}^{\mathrm{msg}}
    =
    \frac{1}{t_\mathrm{pp}}
    \big|\{i \in S_\mathrm{pp} : a_i \neq \hat a_i\}\big|.
\end{equation}
If
\begin{equation}
    \hat e_\mathrm{pp}^{\mathrm{msg}} > \tau_\mathrm{pp}^{\mathrm{msg}},
\end{equation}
the protocol aborts.

The surviving key-round indices are
\begin{equation}
    K_\mathrm{pp} = M_\mathrm{pp} \setminus S_\mathrm{pp},
\end{equation}
and the retained Ping-Pong secret string is
\begin{equation}
    A = (a_i)_{i \in K_\mathrm{pp}}.
\end{equation}

\subsection{Phase II: Kak's three-stage secret-string generation}

Based on Kak's three-stage protocol, we generate a secret string between Alice and Bob. For each round $j\in\{1,\dots,r\}$:
\begin{enumerate}
    \item Alice samples a fresh random bit $d_j\xleftarrow{\$}\mathrm{bits}$ and encodes it as
    \begin{equation}
        \ket{\psi_j} = \ket{ d_j} \in \{\ket{0},\ket{1}\}.
    \end{equation}
    She also chooses a private rotation angle $\theta_j$. Here $R(\theta)=\exp(-i\theta Y)$ is a rotation about the $Y$ axis, so rotations by different angles commute.

    \item Alice applies $R(\theta_j)$ and sends
    \begin{equation}
        \ket{\psi_j^{'}} = R(\theta_j)\ket{ d_j}
    \end{equation}
    to Bob.

    \item Bob chooses his own private angle $\phi_j$, applies $R(\phi_j)$, and returns
    \begin{equation}
        \ket{\psi_j^{''}} = R(\phi_j)R(\theta_j)\ket{ d_j}.
    \end{equation}

    \item Alice applies $R(-\theta_j)$ and transmits back,
    \begin{equation}
        \ket{\psi_j^{'''}} = R(-\theta_j)R(\phi_j)R(\theta_j)\ket{ d_j}.
    \end{equation}

    \item Bob applies $R(-\phi_j)$ and obtains
    \begin{equation}
        \ket{\psi_j^{''''}} = R(-\phi_j)R(-\theta_j)R(\phi_j)R(\theta_j)\ket{ d_j}.
    \end{equation}
    Since $[R(\theta),R(\phi)]=0$, i.e., they are commuting, Bob recovers $\ket{\psi_j^{''''}}= \ket{\psi_j}$ and thus, $\ket{ d_j}$ in the ideal case (noiseless scenario) and measures a bit $\hat d_j$ in the computational basis.
\end{enumerate}

After all $r$ rounds, Alice selects, uniformly at random, a test subset $S_{\mathrm{Kak}}$ of size $t_{\mathrm{Kak}}$ and reveals the bits $\{d_j : j\in S_{\mathrm{Kak}}\}$ on the authenticated classical channel. Bob compares them with the recovered bits and computes
\begin{equation}
    \hat e_{\mathrm{Kak}} = \frac{1}{t_{\mathrm{Kak}}}\big|\{j\in S_{\mathrm{Kak}}: d_j\neq \hat d_j\}\big|.
\end{equation}
If $\hat e_{\mathrm{Kak}} > \tau_{\mathrm{Kak}}$, the protocol aborts. The surviving Kak secret string is
\begin{equation}
    D = (d_j)_{j\in K_{\mathrm{Kak}}}, \qquad K_{\mathrm{Kak}}=\{1,\dots,r\}\setminus S_{\mathrm{Kak}}.
\end{equation}

\subsubsection{Information Reconciliation and Error Verification}
\label{subsec:reconciliation}

The test steps from the two underlying quantum protocols estimates the error rates but we need guarantee all retained bits match. Therefore, before privacy amplification, Alice and Bob perform an information-reconciliation step followed by error verification.

Let the preliminary retained strings be,
\begin{equation}
K_A^{(0)} = A_A \parallel D_A,
\qquad
K_B^{(0)} = A_B \parallel D_B,
\end{equation}
where $K_A^{(0)}$ is Alice's retained raw string and $K_B^{(0)}$ is Bob's retained raw string before reconciliation. Alice sends public reconciliation information
\begin{equation}
C_{\mathrm{EC}}=\mathrm{Syn}(K_A^{(0)})
\end{equation}
to Bob, where $\mathrm{Syn}(\cdot)$ denotes the syndrome or other public error-correction information used by the selected reconciliation code. Bob applies a reconciliation decoder,
\begin{equation}
\widetilde{K}_B=\mathrm{Rec}\left(K_B^{(0)},C_{\mathrm{EC}}\right).
\end{equation}
If the decoder fails, the protocol aborts.

Since reconciliation information is public, its leakage must be included in the privacy-amplification analysis. We denote the reconciliation leakage by
\begin{equation}
\ell_{\mathrm{EC}} = |C_{\mathrm{EC}}|,
\end{equation}
or more generally by an upper bound on the information about $K_A^{(0)}$ revealed by the reconciliation procedure.

After reconciliation, Alice and Bob perform error verification to detect any remaining mismatch. Let $\mathcal{G}=\{g_v\}_{v\in\mathcal{V}}$ be a two-universal hash family with output length $\nu$, and let
\begin{equation}
v \xleftarrow{\$} \mathcal{V}
\end{equation}
be a uniform seed that Bob samples independently after fixing his decoded string $\widetilde{K}_B$. Bob sends $(\mathsf{sid},v)$ to Alice. Using the string she fixed before reconciliation, Alice computes,
\begin{equation}
\omega_A = g_v(K_A^{(0)})
\end{equation}
and sends $\omega_A$ to Bob. Bob accepts the reconciliation step only if
\begin{equation}
g_v(\widetilde{K}_B)=\omega_A.
\end{equation}
If the hashes differ, Bob aborts the protocol run. If they agree, Bob sends Alice an authenticated \texttt{verified} message for this session. Error verification completes when Alice receives this message. She then draws the extractor seed as specified in Phase~III. The verification reply has a fixed value on runs that reach extraction and is implicit in $T_{\mathrm{pre}}$.

For a two-universal verification hash, if $K_A^{(0)}\neq \widetilde{K}_B$, then the probability that the mismatch is not detected is bounded by
\begin{equation}
\Pr\left[
g_v\left(K_A^{(0)}\right)=g_v\left(\widetilde{K}_B\right)\;\middle|\;K_A^{(0)}\neq\widetilde{K}_B\right]\leq 2^{-\nu}.
\end{equation}
We use the following upper bound on the probability of an undetected mismatch,
\begin{equation}
\varepsilon_{\mathrm{ver}}=2^{-\nu}.
\end{equation}
If verification succeeds, Alice sets
\begin{equation}
K_A=K_A^{(0)},
\end{equation}
and Bob sets
\begin{equation}
K_B=\widetilde{K}_B.
\end{equation}
Let $\mathsf{Acc}=1$ denote the event that both parties accept the session after all protocol checks. Once $K_A^{(0)}$ and $\widetilde{K}_B$ are fixed, the verification seed $v$ is sampled uniformly at random and independently of both strings. For each unequal pair of strings that reaches verification, the probability that their hashes agree is at most $2^{-\nu}$. Since final acceptance requires verification to pass, averaging over these pairs gives
\begin{equation}
    \Pr\bigl[\mathsf{Acc}=1 \land K_A\neq K_B\bigr]
    \leq 2^{-\nu}
    = \varepsilon_{\mathrm{ver}}.
    \label{eq:accepted-raw-mismatch}
\end{equation}

The public transcript is updated to include $C_{\mathrm{EC}}$, $v$, and $\omega_A$. The bound $h$ in equation~\eqref{eq:qsst-source-entropy} below already conditions on this information. If a source analysis instead bounds the entropy $h_{\mathrm{src}}$ on the same conditioned state $\rho^\Omega$ (defined below), given $T_{\mathrm{pre}}$ without $C_{\mathrm{EC}}$ and $\omega_A$, then
\begin{equation}
    h \geq h_{\mathrm{src}} - \ell_{\mathrm{leak}},
    \qquad
    \ell_{\mathrm{leak}} = \ell_{\mathrm{EC}} + \nu.
    \label{eq:leak}
\end{equation}

\subsection{Phase III: Extraction and Token Confirmation}

After reconciliation and error verification succeed, Alice and Bob apply privacy amplification to their respective reconciled strings $K_A$ and $K_B$ using the same public extractor seed. Let $T_{\mathrm{pre}}$ denote the public transcript before privacy amplification:
\begin{equation}
T_{\mathrm{pre}} =
\left(
\mathrm{ID}_A,
\mathrm{ID}_B,
\mathrm{s}_{id},
N_A,
N_B,
\mathsf{params},
T_{\mathrm{PP}},
T_{\mathrm{Kak}},
C_{\mathrm{EC}},
v,
\omega_A
\right),
\end{equation}
where $\mathsf{params}$ contains the public protocol parameters, $T_{\mathrm{PP}}$ and $T_{\mathrm{Kak}}$ contain the public information revealed during the Ping-Pong and three-stage phases, $C_{\mathrm{EC}}$ is the public reconciliation information, and $(v,\omega_A)$ are the public error-verification seed and tag.

Let $\Omega$ denote the event that testing, reconciliation, and error verification succeed. For $\Pr[\Omega]>0$, let $\rho^\Omega$ denote the state conditioned on $\Omega$, before Alice draws the extractor seed. The security analysis of the chosen quantum protocol must establish a lower bound $h$ such that
\begin{equation}
    H_{\min}^{\varepsilon}(K_A\mid E,T_{\mathrm{pre}})_{\rho^\Omega}
    \geq h,
    \label{eq:qsst-source-entropy}
\end{equation}
where $E$ is Eve's quantum side information. Given $h$, the quantum leftover hash lemma~\cite{renner2005, tomamichel2017qkd} gives a sufficient condition for extracting $L$ bits,
\begin{equation}
    L \leq h - 2\log_2(1/\varepsilon_{\mathrm{PA}}).
\end{equation}
In the two-phase example, $K_A=A_A\parallel D_A$, so the bound must account for correlations between the retained Ping-Pong and three-stage bits. We use the Ping-Pong and three-stage exchanges to illustrate how two quantum protocols can supply raw bits to QSST. Establishing the finite-key entropy bound in equation~\eqref{eq:qsst-source-entropy} for their combined output is beyond the scope of this work. Tomamichel et al.~\cite{tomamichel2012} describe the finite-key methodology that such an analysis would follow.

Let $\mathcal{F}=\{f_s:\{0,1\}^n\rightarrow\{0,1\}^{L}\}_{s\in\mathcal{S}}$ be a two-universal hash family, where $n=|K_A|$ is the length of the reconciled string. The extractor seed is sampled uniformly at random as
\begin{equation}
    s \xleftarrow{\$} \mathcal{S}.
\end{equation}
After verification succeeds, Alice draws $s$ uniformly and independently of the joint state of the reconciled strings, Eve's side information, and the public protocol history. She announces $s$ over the authenticated classical channel. The final public transcript used for confirmation is then
\begin{equation}
T = (T_{\mathrm{pre}},s).
\end{equation}
The transcript $T$ records the public information from the current session through the choice of extractor seed. For the replay analysis, the adversary's view also includes earlier transcripts and confirmation tags, as well as any quantum memory retained across sessions.

Instead of extracting only the session token, QSST extracts enough material for both the token and the confirmation keys. Let
\begin{equation}
    L = \lambda + \kappa_A + \kappa_B,
\end{equation}
where $\lambda$ is the session-token length, and $\kappa_A,\kappa_B$ are the confirmation-key lengths. Alice and Bob compute
\begin{equation}
    Z_A = f_s(K_A),
    \qquad
    Z_B = f_s(K_B),
\end{equation}
where $Z_A,Z_B\in\{0,1\}^{L}$. These outputs are parsed as
\begin{equation}
    Z_A = \sigma_A \parallel k_A^{(A)} \parallel k_B^{(A)},
\end{equation}
and
\begin{equation}
    Z_B = \sigma_B \parallel k_A^{(B)} \parallel k_B^{(B)}.
\end{equation}

Alice sends Bob the confirmation tag
\begin{equation}
    \mu_A = \mathrm{MAC}_{k_A^{(A)}}(T\parallel\texttt{A-confirm}).
\end{equation}
Bob verifies $\mu_A$ using $k_A^{(B)}$ and his local transcript. If the verification step fails, Bob aborts. If it succeeds, he sends Alice,
\begin{equation}
    \mu_B = \mathrm{MAC}_{k_B^{(B)}}(T\parallel\texttt{B-confirm})
\end{equation}
and accepts locally after sending the tag. Alice accepts locally only after verifying $\mu_B$ using $k_B^{(A)}$ and her local transcript. If Bob's reply never reaches Alice, she times out even though Bob has accepted. The event $\mathsf{Acc}=1$ means that both parties have accepted.

Once local acceptance happens, each party gives its application the peer identifier, the session identifier, and its secret token $\sigma_A$ or $\sigma_B$. For example, a control-plane application may use the token as a secret input to its own session key derivation. Unlike a classical bearer token, the QSST token is never sent over the network; the application proves possession of it, for example by authenticating later requests with a key derived from it. The application keeps the token private and discards it when the session closes. The secrecy bound in Theorem~\ref{th:ts} applies to each party's token once that party accepts locally, before any subsequent application use.

%% file: sections/results.tex
\section{Results}
\label{sec:results}

We analyze four properties of QSST: correctness, token secrecy, transcript binding, and replay resistance. Correctness bounds the probability that both parties accept and obtain different session material. This bound follows from error verification. For token secrecy, we use the entropy bound in equation~\eqref{eq:qsst-source-entropy}, evaluated before the extractor seed is drawn. Theorem~\ref{th:ts} bounds the secrecy of the full output before confirmation. After the confirmation tags become public, it gives a secrecy bound for Alice's token weighted by the probability of acceptance.

Transcript binding concerns verification of two distinct transcripts under the same directional confirmation key. Replay resistance concerns a tag recorded in an earlier session and checked under the receiver's key in a later session. For the second result, we require the receiver's key to be close to uniform before confirmation, given the current transcript, the public history of earlier sessions, and the adversary's quantum memory.

Theorem~\ref{thm:correctness} does not depend on the quantum protocol. Theorems~\ref{th:ts} and~\ref{thm:transcript-binding} are conditional on the entropy bound in equation~\eqref{eq:qsst-source-entropy}, and Theorem~\ref{thm:replay-resistance} on the freshness condition in equation~\eqref{eq:replay-fresh-key}; Theorems~\ref{thm:transcript-binding} and~\ref{thm:replay-resistance} also use the stated MAC assumptions. Theorems~\ref{thm:correctness} and~\ref{th:ts} are stated in the acceptance-weighted form of the correctness and secrecy criteria of~\cite{portmann2014}. A finite-key bound for the Ping-Pong and three-stage exchanges, security under concurrent sessions, and first-contact authentication remain open.

\subsection{Correctness of the Protocol}
Let $Z_A$ and $Z_B$ denote Alice's and Bob's extractor outputs, respectively. Each output contains the session token and both directional confirmation keys.

\begin{theorem}[Correctness]
\label{thm:correctness}
Suppose Alice and Bob follow the protocol over the authenticated classical control channel. If the verification hash is two-universal with $\nu$ output bits and its seed is sampled uniformly and independently after the strings to be verified are fixed, then
\begin{equation}
    \Pr\bigl[\mathsf{Acc}=1 \land Z_A\neq Z_B\bigr]
    \leq \varepsilon_{\mathrm{ver}} = 2^{-\nu}.
\end{equation}
In an honest noiseless execution, this probability is zero.
\end{theorem}

\begin{proof}
In the Ping-Pong phase, Bob prepares $\ket{\Phi^+}_{h_it_i}$. If Alice applies $Z^{a_i}$ to the travel qubit, then
\begin{equation}
    (I\otimes Z^{a_i})\ket{\Phi^+}=
\begin{cases}
\ket{\Phi^+}, & a_i=0,\\
\ket{\Phi^-}, & a_i=1.
\end{cases}
\end{equation}
Thus Bob's Bell-basis measurement recovers $\hat a_i=a_i$ for every retained message round in the ideal noiseless setting. Therefore, $A_A=A_B$.

In the three-stage phase, Alice and Bob apply commuting rotations. For each retained round,
\begin{equation}
    R(-\phi_j)R(-\theta_j)R(\phi_j)R(\theta_j)=I,
\end{equation}
because $[R(\theta_j),R(\phi_j)]=0$. Hence Bob recovers $\ket{d_j}$ and obtains $\hat d_j=d_j$, so $D_A=D_B$.

Therefore,
\begin{equation}
    K_A=A_A\parallel D_A=A_B\parallel D_B=K_B.
\end{equation}

In the noisy case, equal reconciled strings still give equal outputs because Alice and Bob use the same extractor seed $s$. Thus, if both parties accept and $Z_A\neq Z_B$, their reconciled strings must also differ. It follows that
\begin{equation}
    \Pr\bigl[\mathsf{Acc}=1 \land Z_A\neq Z_B\bigr]
    \leq
    \Pr\bigl[\mathsf{Acc}=1 \land K_A\neq K_B\bigr]
    \leq 2^{-\nu},
\end{equation}
where the last inequality follows from equation~\eqref{eq:accepted-raw-mismatch}.
\end{proof}

For $p_{\mathrm{acc}}=\Pr[\mathsf{Acc}=1]>0$, the corresponding probability of disagreement among accepted sessions satisfies
\begin{equation}
    \Pr\bigl[Z_A\neq Z_B \mid \mathsf{Acc}=1\bigr]
    \leq \min\left\{1,\frac{2^{-\nu}}{p_{\mathrm{acc}}}\right\}.
\end{equation}

\subsection{Token Secrecy}
Let $\Omega$ denote the event that testing, reconciliation, and error verification succeed. We use the entropy bound in equation~\eqref{eq:qsst-source-entropy} for the state conditioned on $\Omega$, before Alice draws the extractor seed. We first bound the secrecy of the full extractor output before confirmation. We then bound the secrecy of the accepted token after the confirmation tags are public.

\begin{theorem}[Token secrecy]
\label{th:ts}
We suppose equation~\eqref{eq:qsst-source-entropy} holds on the state conditioned on $\Omega$, with smoothing in purified distance. Let $p_\Omega=\Pr[\Omega]>0$. Alice samples a fresh, independent uniform seed $s$ for a two-universal hash family and computes $Z_A=f_s(K_A)$, where $L=\lambda+\kappa_A+\kappa_B$ is the output length. Write $T=(T_{\mathrm{pre}},s)$. Before confirmation,
\begin{equation}
    \Delta\!\left(\rho^\Omega_{Z_AET},
                  U_L\otimes\rho^\Omega_{ET}\right)
    \leq \varepsilon_{\mathrm{ext}},
    \qquad
    \varepsilon_{\mathrm{ext}}
    = 2\varepsilon+\tfrac12\,2^{(L-h)/2},
    \label{eq:qsst-extraction}
\end{equation}
where $U_L$ is uniform on $L$ bits and
$\Delta(\rho,\omega)=\tfrac12\|\rho-\omega\|_1$.

Let $W$ denote Eve's view at the end of confirmation, including her quantum side information, the public transcript, and the confirmation tags. If $p_{\mathrm{acc}}=\Pr[\mathsf{Acc}=1]>0$, Alice's accepted token satisfies,
\begin{equation}
    p_{\mathrm{acc}}\,
    \Delta\!\left(
        \rho_{\sigma_A W\mid\mathsf{Acc}=1},
        U_\lambda\otimes\rho_{W\mid\mathsf{Acc}=1}
    \right)
    \leq 2\bigl(p_\Omega\varepsilon_{\mathrm{ext}}
                +\varepsilon_{\mathrm{ver}}\bigr).
    \label{eq:qsst-accepted-token}
\end{equation}
If $p_{\mathrm{acc}}=0$, the acceptance-weighted secrecy error in equation~\eqref{eq:qsst-accepted-token} is defined to be zero. The same bound holds for Bob's token $\sigma_B$, and with $\mathsf{Acc}=1$ replaced by the event that the party holding the token accepts locally.
\end{theorem}

\begin{proof}
On reaching extraction, the seed is independent of the reconciled strings and of $(E,T_{\mathrm{pre}})$. Applying the quantum leftover hash lemma~\cite{renner2005, tomamichel2017qkd} with this side information gives equation~\eqref{eq:qsst-extraction}. The public seed is included in $T$.

To analyze confirmation, first consider an execution in which Bob uses Alice's extracted output. This can change the execution only if unequal strings passed error verification. For each unequal pair, the verification hashes agree with probability at most $2^{-\nu}$. Hence,
\begin{equation}
    \Pr[\Omega\land K_A\neq K_B]\leq\varepsilon_{\mathrm{ver}}.
\end{equation}

Next, replace the shared output on $\Omega$ with an independent uniform $L$-bit string. By equation~\eqref{eq:qsst-extraction}, this changes the unconditioned state by at most $p_\Omega\varepsilon_{\mathrm{ext}}$ in trace distance. In this ideal execution, the token is independent of both confirmation keys and Eve's view. The confirmation procedure uses only the confirmation keys and public messages, so the token remains uniform and independent of Eve's view when the parties accept.

Let $d=\varepsilon_{\mathrm{ver}}+p_\Omega\varepsilon_{\mathrm{ext}}$. Restricting the real and ideal states to the acceptance event without renormalizing cannot increase their trace distance, so it remains at most $d$. Their marginals on $W$ also differ by at most $d$. The triangle inequality therefore gives the bound $2d$ in equation~\eqref{eq:qsst-accepted-token}. The argument uses only that no acceptance decision depends on the token, and in both modified executions Bob's token equals Alice's, so it applies unchanged to $\sigma_B$ and to either party's local acceptance.
\end{proof}

\subsection{Transcript Binding}

Consider one direction of confirmation under a fixed key $k$. For Alice-to-Bob confirmation, the authenticated message is $M(T)=T\parallel\texttt{A-confirm}$. For Bob-to-Alice confirmation, the role label is \texttt{B-confirm}. We assume a canonical encoding of the transcript and role label, so distinct transcripts give distinct messages in each direction.

\begin{theorem}[Transcript binding]
\label{thm:transcript-binding}
Consider a session that reaches confirmation. Let $V$ denote the adversary's view before the confirmation tag is generated, including the public transcript and any quantum side information. Assume that the directional confirmation key $k$ satisfies
\begin{equation}
    \Delta\!\left(\rho_{kV},U_{\kappa}\otimes\rho_V\right)
    \leq \varepsilon_{\mathrm{ext}},
\end{equation}
where $U_{\kappa}$ is a uniform key of the same length. Assume that the MAC is existentially unforgeable against a quantum polynomial-time adversary with classical access to the tagging oracle.

Let $\mathsf{BindBreak}$ be the event that a tag generated for $M(T)$ verifies under the same key for $M(T')$, where $T'\neq T$ and $M(T')$ has never been submitted for tagging under that key. Then
\begin{equation}
    \Pr[\mathsf{BindBreak}]
    \leq \varepsilon_{\mathrm{ext}}
    + \mathrm{Adv}^{\mathrm{EUF\text{-}CMA}}_{\mathrm{MAC}}(\mathcal{B}),
\end{equation}
where $\mathcal{B}$ is the MAC forger constructed in the proof.
\end{theorem}

\begin{proof}
By the pre-confirmation key assumption, replacing $k$ with a uniform key independent of $V$ changes the probability of $\mathsf{BindBreak}$ by at most $\varepsilon_{\mathrm{ext}}$.

In the uniform-key experiment, $\mathcal{B}$ obtains the tag $\mu$ for $M(T)$ from its tagging oracle and gives it to the adversary. If the adversary transfers $\mu$ to a distinct transcript $T'$ for which verification succeeds, $\mathcal{B}$ outputs $(M(T'),\mu)$. Canonical encoding gives $M(T')\neq M(T)$. Since $M(T')$ was never submitted for tagging under this key, the output is a valid MAC forgery. Adding the key-replacement error gives the stated bound.
\end{proof}

\subsection{Replay Resistance}
Consider sequential sessions and fix one direction of confirmation in a target session $j$. For Alice-to-Bob confirmation, let $k_j$ be the verification key that Bob derives from his reconciled string using the public extractor seed $s_j$. The message Bob verifies is $M_j=T_j\parallel\texttt{A-confirm}$. The reverse direction uses Alice's local verification key and the label \texttt{B-confirm}.

Let $\mathcal{H}_{<j}$ contain the public transcripts, confirmation tags, and outcomes of all earlier sessions. Let $E_j$ include the adversary's quantum memory across sessions, and write $V_j=(\mathcal{H}_{<j},E_j,T_j)$. Conditioned on session $j$ reaching confirmation, assume that, before either party sends a confirmation tag,
\begin{equation}
    \Delta\!\left(
        \rho_{k_j V_j},
        U_{\kappa}\otimes\rho_{V_j}
    \right)
    \leq \varepsilon_{\mathrm{fresh}},
    \label{eq:replay-fresh-key}
\end{equation}
where $U_{\kappa}$ is a uniform key of the required length. Given sufficient smooth conditional min-entropy of the receiver's reconciled string conditioned on $\mathcal{H}_{<j}$, $E_j$, and the pre-seed transcript, privacy amplification bounds the distance of $k_j$ from uniform on average over the fresh public seed $s_j$. Eve may observe $s_j$ before deciding whether to deliver it. The analysis of a concrete protocol must therefore establish equation~\eqref{eq:replay-fresh-key} for the sessions that reach confirmation.

For the confirmation MAC, define
\begin{equation}
    \beta_{\mathrm{MAC}}
    = \max_{m,\mu}
      \Pr_{k\leftarrow U_{\kappa}}\!
      \left[\mathrm{Verify}_{k}(m,\mu)=1\right].
    \label{eq:replay-mac}
\end{equation}
This quantity bounds the probability that a fixed tag verifies for a fixed message under an independently sampled uniform key.

\begin{theorem}[Replay resistance across sessions]
\label{thm:replay-resistance}
Suppose the adversary has recorded at most $q$ confirmation tags before session $j$ begins. Let $\mathsf{Replay}_j$ be the event that the receiver accepts one of these tags in the chosen direction of session $j$. Under equation~\eqref{eq:replay-fresh-key},
\begin{equation}
    \Pr[\mathsf{Replay}_j]
    \leq
    \min\!\left\{1,\,
        \varepsilon_{\mathrm{fresh}}+q\,\beta_{\mathrm{MAC}}
    \right\}.
\end{equation}
\end{theorem}

\begin{proof}
Condition on session $j$ reaching confirmation. Let $B_j$ be the event that at least one recorded tag is valid for $M_j$ under the receiver's key. Replay success implies $B_j$, even if the adversary waits to see the current confirmation traffic before choosing which old tag to submit.

The event $B_j$ depends only on the recorded tags, the current message, and the receiver's key. By equation~\eqref{eq:replay-fresh-key}, replacing that key with an independent uniform key changes $\Pr[B_j]$ by at most $\varepsilon_{\mathrm{fresh}}$. With the uniform key, fix the public history and $T_j$. This fixes both the recorded tags and $M_j$. By equation~\eqref{eq:replay-mac}, each recorded tag verifies with probability at most $\beta_{\mathrm{MAC}}$. A union bound over at most $q$ tags gives $\Pr[B_j]\leq q\,\beta_{\mathrm{MAC}}$ in the uniform-key case. Adding $\varepsilon_{\mathrm{fresh}}$ gives the claimed bound conditioned on reaching confirmation. A session that aborts earlier cannot accept a replay, so the same upper bound holds unconditionally.
\end{proof}

\subsection{Parameter and Overhead Implications}

The security results give a sizing rule for the amount of quantum-derived raw material required by QSST. Let $h$ be the lower bound in equation~\eqref{eq:qsst-source-entropy}. A sufficient condition for extracting the token and both confirmation keys is,
\begin{equation}
    \lambda+\kappa_A+\kappa_B
    \leq h-2\log_2(1/\varepsilon_{\mathrm{PA}}).
\end{equation}

The bound $h$ in equation~\eqref{eq:qsst-source-entropy} already accounts for the public transcript $T_{\mathrm{pre}}$. A source proof that starts before disclosure must account for the test and control messages, reconciliation data, and the verification seed and tag, for example through equation~\eqref{eq:leak}. It must also account for conditioning on $\Omega$. If the proof uses sampled error rates to bound the entropy, it must specify how the sample is drawn and how the probability of parameter-estimation failure enters the bound.

For example, setting $\varepsilon_{\mathrm{PA}}=2^{-64}$ gives a margin of $128$ bits under the sizing rule above. Extracting $384$ bits, therefore, requires $h\geq512$, and extracting $768$ bits requires $h\geq896$. Both values refer to smooth conditional min-entropy after public disclosure. With $\varepsilon=2^{-66}$, equation~\eqref{eq:qsst-extraction} gives $\varepsilon_{\mathrm{ext}}\leq 2^{-64}$ in both cases.

We compare QSST with authenticated QKD for a session that requires one token and two directional confirmation keys. Let each of the three outputs have length $b$. QSST extracts $3b$ bits from the reconciled string. A QKD implementation can deliver the same number of secret bits, split them into the three outputs, and use the same confirmation messages. Both constructions therefore use $384$ extracted bits when $b=128$ and $768$ when $b=256$.

Another baseline uses a fresh $256$-bit QKD key per session as input to HKDF-Expand with SHA-256~\cite{krawczyk2010hkdf}. The parties derive the token and confirmation keys using the session context and a distinct label for each output. This baseline uses $256$ QKD bits for either choice of $b$ and relies on the computational security of HKDF for the expanded outputs. In contrast, QSST spends more extracted bits, but before confirmation Theorem~\ref{th:ts} shows that Alice's token and both confirmation keys are jointly close to uniform given Eve's quantum information and the public transcript, an information-theoretic guarantee given equation~\eqref{eq:qsst-source-entropy}. After the tags are public, equation~\eqref{eq:qsst-accepted-token} bounds the secrecy error of Alice's token, weighted by the probability that both parties accept. The replay bound in Theorem~\ref{thm:replay-resistance} uses the receiver-key assumption in equation~\eqref{eq:replay-fresh-key} and the fixed-tag verification probability $\beta_\mathrm{MAC}$ in equation~\eqref{eq:replay-mac}, which depends on the chosen MAC. For example, if each message and key determine a unique valid tag and, for every fixed message, that tag is uniform over $\{0,1\}^{t_\mathrm{MAC}}$ under a uniform key, as for strongly universal hash families~\cite{wegman1981}, then $\beta_\mathrm{MAC}=2^{-t_\mathrm{MAC}}$.

Table~\ref{tab:qsst-costs} compares the resources used to establish one $b$-bit token and two $b$-bit confirmation keys. The two QKD baselines use the same confirmation messages as QSST.

\begin{table}[tbp]
\centering
\small
\setlength{\extrarowheight}{4pt}
\caption{Resource comparison for QSST and authenticated QKD for a session
requiring one token and two directional confirmation keys, each of length $b$.}
\label{tab:qsst-costs}
\begin{tabularx}{\linewidth}{|>{\raggedright\arraybackslash}p{2.7cm}
                              >{\raggedright\arraybackslash}X
                              >{\raggedright\arraybackslash}X|}
\hline
\textbf{Resource} & \textbf{Two-exchange QSST} & \textbf{Authenticated QKD baselines} \\[4pt]
\hline
Quantum transmissions &
$m+|M_{\mathrm{pp}}|+3r$ one-qubit transmissions in a completed, loss-free run. &
Depend on the QKD implementation, channel loss, and the number of secret bits delivered. \\[4pt]
Reconciliation and verification &
Alice sends the syndrome ($\ell_{\mathrm{EC}}$ bits). Bob sends the seed $v$, Alice returns a $\nu$-bit tag, and Bob reports success on a match. &
Handled within the QKD protocol before the key is delivered. \\[4pt]
Session material &
Privacy amplification outputs $3b$ bits ($384$ for $b=128$, $768$ for $b=256$), requiring $h \ge 512$ or $896$ at $\varepsilon_{\mathrm{PA}}=2^{-64}$. &
Direct splitting needs $384$ or $768$ delivered QKD bits. The HKDF baseline uses a fresh $256$-bit QKD key in either case. \\[4pt]
Output security &
Before confirmation, token and both confirmation keys are jointly close to uniform, given equation~\eqref{eq:qsst-source-entropy}, and after the tags are public, the token's secrecy is bounded by equation~\eqref{eq:qsst-accepted-token}.  &
Direct splitting: information-theoretic. HKDF: expanded outputs are computationally secure. \\[4pt]
Confirmation traffic &
Two directional MAC tags of $t_{\mathrm{MAC}}$ bits each. &
The same two tags, $2t_{\mathrm{MAC}}$ bits in total. \\[4pt]
\hline
\end{tabularx}
\end{table}

\subsection{Joint exposure and token leakage}
Consider two independent, uniform $L$-bit blocks $A$ and $D$ at the input to privacy amplification, where $L=\lambda+\kappa_A+\kappa_B$. In this example, Eve either learns a block in full or receives an erasure flag. Her view $V$ consists of these observations. Each block is exposed with probability $p$, and $p_{\mathrm{both}}$ is the probability that both are exposed. The exposure flags are independent of the block values.

Represent the blocks as elements of $\mathbb{F}_{2^L}$ and set $Z=A+SD$, where $S$ is a fresh, uniform public seed in the same field. This hash family is two-universal because two distinct input pairs collide for at most one seed. Let $\sigma$ be the first $\lambda$ bits of $Z$. When $S=0$, the token is determined by $A$ alone. When $S\ne 0$, either hidden block makes $Z$ uniform given Eve's observations. Thus, before confirmation,
\begin{equation}
     I(\sigma;V,S)
    = \lambda\bigl[2^{-L}p+(1-2^{-L})p_{\mathrm{both}}\bigr].
\end{equation}
If the blocks are always exposed together, then $p_{\mathrm{both}}=p$ and Eve learns $\lambda p$ bits on average. If the exposures are independent, then $p_{\mathrm{both}}=p^2$, and the leakage is strictly smaller for $0<p<1$. Both cases use $2L$ input bits and produce a $\lambda$-bit token.

QSST's contribution is to relate the entropy of the reconciled quantum data to the secrecy of the token after the confirmation tags are public. The same calculation applies to two runs of a single protocol with the same exposure probabilities. Establishing whether Ping-Pong and Kak's three-stage exchange reduce joint exposure relative to that baseline requires a protocol-specific analysis. The bit counts above describe the output of privacy amplification. Comparing quantum transmissions per accepted session would also require finite-key rates, channel losses, and abort probabilities for the chosen implementations.

%% file: sections/discussions.tex
\section{Discussion and Conclusions}
\label{sec:discussion}

This paper introduced QSST as a quantum-assisted session-token mechanism for quantum-augmented networks. While the majority of quantum communication research focuses on key distribution, secure direct communication, signatures, or identity authentication, the intermediate session layer has received comparatively less attention. QSST addresses this gap by using quantum-derived entropy to establish a short-lived, transcript-bound session artifact: a session token together with directional confirmation keys.

The secrecy analysis starts from the entropy bound in equation~\eqref{eq:qsst-source-entropy}, evaluated after error verification and before Alice draws the extractor seed. Theorem~\ref{th:ts} bounds the secrecy error of the full output before confirmation. After the confirmation tags become public, it bounds the secrecy error of Alice's token on joint acceptance, weighted by the probability that both parties accept.

Fresh nonces distinguish session transcripts, and the directional confirmation tags authenticate those transcripts. Across sequential sessions, the probability that a receiver accepts a recorded tag depends on the number of recorded tags, the secrecy of the receiver's current verification key given the session history, and the probability that a fixed tag verifies under an independent uniform key. In this sense, QSST does not replace classical authentication, rather, it augments an authenticated classical control channel with fresh quantum-derived session material.

This framing also helps us in limiting the scope of the security claim presented here. The manuscript does not provide a complete finite-key proof for the specific Ping-Pong and three-stage exchanges. Instead, these phases illustrate how interactive quantum communication may supply raw material for a session-token layer. For any concrete instantiation, the required entropy bound must be derived from the observed error rates, loss behavior, reconciliation leakage, verification leakage, finite-size statistics, and adversarial model for respective protocols used within the QSST layer.

In a loss-free run that completes both quantum exchanges, the illustrative construction uses $m+|M_{\mathrm{pp}}|+3r$ one-qubit transmissions. Each Ping-Pong round uses one forward transmission, each message round adds a return transmission, and each three-stage round uses three transmissions. Comparing transmissions per accepted session with authenticated QKD also requires finite-key rates and abort probabilities at a common security target.

There are still several limitations that need to be addressed in future work. (1) QSST assumes an authenticated classical control channel and therefore does not solve first-contact identity authentication. If the authentication material is compromised before or during a session, Eve can impersonate either party in that session; compromise after a session ends does not, by itself, expose tokens established while the channel was authenticated, since their secrecy rests on equation~\eqref{eq:qsst-source-entropy} rather than on the authentication keys. (2) In addition, combining multiple quantum phases does not automatically increase secrecy unless the final reconciled string has sufficient smooth conditional min-entropy against the adversary. (3) Future work should derive finite-key entropy bounds for concrete QSST instantiations, compare alternative quantum entropy-generation primitives, evaluate implementation overhead in realistic quantum-augmented network simulations, and extend the framework to multiparty or networked session-token establishment.

Overall, QSST provides a first step toward treating quantum-derived entropy not only as a source of long encryption keys, but also as a shorter session-layer resource for freshness, transcript binding, and confirmation in hybrid quantum-classical networks.

%% file: sections/acknowledgments.tex
\section*{Acknowledgments}
N/A

%% file: sections/funding.tex
\section*{Funding}
N/A
% Add the funding statement here.

%% file: sections/author-contributions.tex
\section*{Author contributions}

All authors contributed equally to the manuscript.

%% file: sections/conflict-of-interest.tex
\section*{Conflict of interest}

No conflict of interest.

%% file: sections/data-availability.tex
\section*{Data availability statement}
No datasets were generated or analyzed during the current study.

%% file: sections/publishers-note.tex
\PublishersNote

%% file: sections/copyright.tex
\cright

%% file: main.bbl
\begin{thebibliography}{10}

\bibitem{jha2025quantum}
N.~Jha, A.~Parakh, and M.~Subramaniam.
\newblock Quantum key distribution: bridging theoretical security proofs,
  practical attacks, and error correction for quantum-augmented networks.
\newblock {\em Cryptologia}, pages 1--58, 2025.

\bibitem{murta2020quantum}
G.~Murta, F.~Grasselli, H.~Kampermann, and D.~Bru{\ss}.
\newblock Quantum conference key agreement: a review.
\newblock {\em Adv Quantum Technol}, 3(11):2000025, 2020.

\bibitem{proietti2021experimental}
M.~Proietti, J.~Ho, F.~Grasselli, P.~Barrow, M.~Malik, and A.~Fedrizzi.
\newblock Experimental quantum conference key agreement.
\newblock {\em Sci Adv}, 7(23):eabe0395, 2021.

\bibitem{jha2025improved}
N.~Jha, A.~Parakh, and M.~Subramaniam.
\newblock An improved quantum anonymous notification protocol for
  quantum-augmented networks.
\newblock {\em Front Quantum Sci Technol}, 5:1704298, 2026.

\bibitem{jha2024joint}
N.~Jha, A.~Parakh, and M.~Subramaniam.
\newblock Joint encryption and error correction for secure quantum
  communication.
\newblock {\em Sci Rep}, 14(1):24542, 2024.

\bibitem{barker2017recommendation}
E.~Barker, L.~Chen, S.~Keller, A.~Roginsky, A.~Vassilev, and R.~Davis.
\newblock Recommendation for pair-wise key-establishment schemes using discrete
  logarithm cryptography.
\newblock Technical report, National Institute of Standards and Technology,
  Gaithersburg, MD, 2017.

\bibitem{dowling2021cryptographic}
B.~Dowling, M.~Fischlin, F.~G{\"u}nther, and D.~Stebila.
\newblock A cryptographic analysis of the {TLS} 1.3 handshake protocol.
\newblock {\em J Cryptol}, 34(4):37, 2021.

\bibitem{canetti2001}
R.~Canetti and H.~Krawczyk.
\newblock Analysis of key-exchange protocols and their use for building secure
  channels.
\newblock In {\em International Conference on the Theory and Applications of
  Cryptographic Techniques ({EUROCRYPT} 2001)}, pages 453--474, Berlin,
  Heidelberg, 2001. Springer.

\bibitem{shaban2024secured}
M.~Shaban and M.~Ismail.
\newblock Secured quantum identity authentication protocol for quantum
  networks.
\newblock In {\em 2024 {IEEE} 100th Vehicular Technology Conference
  ({VTC2024-Fall})}, pages 1--6. IEEE, 2024.

\bibitem{prajapat2024designing}
S.~Prajapat, P.~Kumar, S.~Kumar, A.~K. Das, S.~Shetty, and M.~S. Hossain.
\newblock Designing high-performance identity-based quantum signature protocol
  with strong security.
\newblock {\em IEEE Access}, 12:14647--14658, 2024.

\bibitem{arrazola2015multiparty}
J.~M. Arrazola, P.~Wallden, and E.~Andersson.
\newblock Multiparty quantum signature schemes, 2015.
\newblock arXiv:1505.07509.

\bibitem{li2020quantum}
Z.~Li, D.~Wang, and E.~Morais.
\newblock Quantum-safe round-optimal password authentication for mobile
  devices.
\newblock {\em IEEE Trans Dependable Secure Comput}, 19(3):1885--1899, 2020.

\bibitem{wang2021experimental}
L.~J. Wang, K.~Y. Zhang, J.~Y. Wang, J.~Cheng, Y.~H. Yang, S.~B. Tang, D.~Yan,
  Y.~L. Tang, Z.~Liu, Y.~Yu, et~al.
\newblock Experimental authentication of quantum key distribution with
  post-quantum cryptography.
\newblock {\em npj Quantum Inf}, 7(1):67, 2021.

\bibitem{illiano2022quantum}
J.~Illiano, M.~Caleffi, A.~Manzalini, and A.~S. Cacciapuoti.
\newblock Quantum internet protocol stack: a comprehensive survey.
\newblock {\em Comput Netw}, 213:109092, 2022.

\bibitem{jha2024ml}
N.~Jha, A.~Parakh, and M.~Subramanian.
\newblock A {ML} based approach to quantum augmented {HTTP} protocol.
\newblock In {\em 2024 {IEEE} International Conference on Quantum Computing and
  Engineering ({QCE})}, volume~2, pages 591--592. IEEE, 2024.

\bibitem{jha2025towards}
N.~Jha, A.~Parakh, and M.~Subramaniam.
\newblock Towards a quantum-classical augmented network.
\newblock In {\em Quantum Computing, Communication, and Simulation {V}}, volume
  13391, pages 72--86. SPIE, 2025.

\bibitem{luo2024dynamic}
S.~Luo, Z.~Li, and X.~Wei.
\newblock Dynamic quantum session key agreement protocol based on $d$-level
  mutually unbiased bases.
\newblock {\em Quantum Inf Process}, 23(12):386, 2024.

\bibitem{rubiogarcia2024qkdtls}
C.~Rubio~Garcia, A.~Cano~Aguilera, J.~J. Vegas~Olmos, S.~Rommel, and
  I.~Tafur~Monroy.
\newblock Integrating quantum key distribution into {TLS} 1.3: a transport
  layer approach to quantum-resistant communications in optical networks.
\newblock In {\em Optical Fiber Communication Conference}, 2024.

\bibitem{bostrom2002pingpong}
K.~Bostr{\"o}m and T.~Felbinger.
\newblock Deterministic secure direct communication using entanglement.
\newblock {\em Phys Rev Lett}, 89(18):187902, 2002.

\bibitem{kak2006three}
S.~Kak.
\newblock A three-stage quantum cryptography protocol.
\newblock {\em Found Phys Lett}, 19(3):293--296, 2006.

\bibitem{renner2005}
R.~Renner.
\newblock {\em Security of quantum key distribution}.
\newblock PhD thesis, ETH Zurich, Zurich, 2005.
\newblock arXiv:quant-ph/0512258.

\bibitem{tomamichel2017qkd}
M.~Tomamichel and A.~Leverrier.
\newblock A largely self-contained and complete security proof for quantum key
  distribution.
\newblock {\em Quantum}, 1:14, 2017.

\bibitem{tomamichel2012}
M.~Tomamichel, C.~C.~W. Lim, N.~Gisin, and R.~Renner.
\newblock Tight finite-key analysis for quantum cryptography.
\newblock {\em Nat Commun}, 3:634, 2012.

\bibitem{portmann2014}
C.~Portmann and R.~Renner.
\newblock Cryptographic security of quantum key distribution, 2014.
\newblock arXiv:1409.3525.

\bibitem{krawczyk2010hkdf}
H.~Krawczyk and P.~Eronen.
\newblock {HMAC}-based extract-and-expand key derivation function ({HKDF}),
  2010.
\newblock RFC 5869.

\bibitem{wegman1981}
M.~N. Wegman and J.~L. Carter.
\newblock New hash functions and their use in authentication and set equality.
\newblock {\em J Comput Syst Sci}, 22(3):265--279, 1981.

\end{thebibliography}
